# Two-band superconductivity in $NbSe_{1.8}Te_{0.2}$

M Yadav[1], P Kumar[1], P Das[1], K Yadav[1], L Prajapat[1] and S Patnaik[1*]

[1] *School of Physical Sciences, Jawaharlal Nehru University, New Delhi (110067), India*

**Corresponding author: spatnaik@jnu.ac.in*

## Abstract

Layered transition metal dichalcogenides host a rich competition between charge density wave (CDW) order and superconductivity, yet how site disorder reshapes the superconducting ground state remains poorly understood. Here we report that Te substitution at the Se site in $NbSe_{2-x}Te_x$ drives a disorder-driven evolution of the superconducting state. Even at this modest substitution level, CDW order is completely suppressed, revealing the fragility of long-range charge ordering against local structural disorder. The resulting enhancement of the upper critical field beyond the Pauli limit points to spin-orbit coupling, promoted by Te substitution and the associated local inversion symmetry breaking, protecting the paired state. $H_{c2}(T)$ analysis within a two-band framework reveals strongly unequal intraband diffusivities, demonstrating that Te substitution scatters quasiparticles with pronounced band selectivity. The two Fermi surface sheets respond differently to the same disorder potential. Interband coupling nonetheless remains finite, sustaining multiband coherence and preventing collapse into single-band behavior. Disorder thus acts as a band-selective perturbation that destabilizes CDW order while preserving the interband pairing channel and enhancing the multiband superconducting condensate.

# I. Introduction

Disorder plays an important role in determining the superconducting properties of multiband systems, where multiple electronic bands contribute to the superconducting condensate [1,2]. The response of these bands to impurity scattering can differ depending on their orbital character and associated electronic properties [2,3]. In particular, differences in the electronic diffusivities of the participating bands can significantly influence the field-dependent superconducting behaviour [3,4]. Understanding these band-dependent effects provides valuable insight into how disorder modifies the electronic structure and influences the resulting superconducting state. Layered transition-metal dichalcogenides (TMDs) offer a particularly interesting platform for investigating these effects because of their multiband electronic structures and substantial spin–orbit interactions [6-8]. The coexistence of superconductivity with other electronic phases, particularly charge-density-wave (CDW) order, further enriches the physical properties of these materials [9,10].

2H-$NbSe_2$ provides an interesting platform for examining superconductivity in a material where multiple electronic bands coexist with a competing CDW phase [11,12]. Below approximately 33 K, the formation of CDW order modifies the electronic states near the Fermi level, while superconductivity emerges at around 7.2 K [5,13]. The electronic structure of $NbSe_2$ is characterized by several Fermi-surface sheets arising primarily from Nb-4d orbitals, together with contributions from Se-4p orbitals [14,15]. These distinct orbital contributions provide a basis for considering how different electronic states may respond differently to changes in the chalcogen environment. In particular, the superconducting properties of $NbSe_2$ have been associated with more than one characteristic gap scale, although the precise interpretation of the gap distribution remains debated [16,17]. While some studies support a multiband superconducting description, others have considered a strongly anisotropic gap within a single-band framework [13,18]. Moreover, the electronic structure below the CDW transition is not identical to that of the normal state, since the CDW reconstructs parts of the Fermi surface. This makes $NbSe_2$ particularly interesting for investigating how modifications to its chalcogen sublattice influence the relationship between its electronic structure, competing ordered phases and superconductivity.

Chalcogen substitution provides an effective route to introducing disorder into $NbSe_2$ while retaining its characteristic layered structural framework [19]. Replacing Se with another chalcogen modifies the local atomic arrangement and electronic environment, potentially influencing the stability of competing electronic phases. Since CDW order involves a coherent periodic modulation of the electronic charge density and the lattice, random substitutional disorder can disrupt its long-range coherence [11,12,20]. Superconductivity, in contrast, can remain comparatively robust against certain types of nonmagnetic disorder, depending on the nature of the pairing state and the scattering processes involved [3,20,21]. This difference in their sensitivity to disorder makes chalcogen-substituted $NbSe_2$ compounds interesting systems for investigating the evolution of superconductivity in the absence of detectable

CDW order [19]. However, the influence of substitution is not universal and depends strongly on the chemical nature of the substituting element [22,23]. Differences in atomic size, bonding characteristics and electronic configuration can produce distinct local structural distortions and electronic modifications, leading to variations in the resulting superconducting properties.

In this context, Te substitution presents an interesting opportunity to investigate the effects of local structural and electronic modifications in $NbSe_2$ [24]. Although Se and Te are nominally isovalent, their substantial difference in atomic size and chemical environment can introduce local distortions within the chalcogen sublattice. Such distortions can modify the local electronic potential and symmetry environment of the Nb layers, potentially influencing the spin–orbit-coupled electronic states. This is particularly relevant in 2H-$NbSe_2$, where the individual layers lack local inversion symmetry, giving rise to spin–orbit-coupled electronic states, despite the globally centrosymmetric nature of the crystal structure [25,26]. Te-induced modifications of the local structural environment may therefore influence the response of the superconducting state to an applied magnetic field, particularly through changes in paramagnetic pair-breaking [25-27]. Furthermore, the different orbital contributions to the Nb- and Se-derived Fermi-surface sheets suggest that Te-induced disorder may affect the participating bands unequally. Such band-dependent scattering can produce differences in the electronic diffusivities of the two bands, which may significantly influence the temperature dependence of the upper critical field [3,4]. However, increasing Te concentration can also modify the crystallographic stacking arrangement and stabilize structural modifications beyond the 2H polytype [28-31]. These structural changes may simultaneously alter the electronic structure and interlayer coupling, making it difficult to isolate the effects associated specifically with substitution induced disorder. To investigate Te incorporation within a consistent structural framework, we therefore restrict the present study to the nominal composition $NbSe_{1.8}Te_{0.2}$ (x = 0.2), which retains the 2H structure. This allows us to examine the influence of Te-related disorder on the superconducting properties without the additional complications associated with a change in crystal polytype [30,31].

In this work, we study the structural and superconducting properties of single crystalline 2H-$NbSe_{1.8}Te_{0.2}$. The crystals become superconducting below an onset $T_c$ of about 4.8 K, and the transport measurements show no discernible CDW anomaly. The upper critical field curves upward at low temperatures, a behaviour that a single-band model cannot describe. Two-band model reproduces it well and points to a large imbalance in the electronic diffusivities of the two bands, together with distinct scattering contributions in each. The in-plane upper critical field also exceeds the Pauli limit. Analysis of the superfluid density within a dirty-limit two-band framework reveals two distinct gap scales, each finite over the entire Fermi surface, which supports a multiband pairing state. These findings highlight the robustness of multiband superconductivity against Te-induced disorder and provide insight into how local structural perturbations influence the superconducting state in the absence of a discernible CDW signature.

# II. Experimental details

Single crystals of $NbSe_{2-x}Te_x$ (x = 0 and 0.2) were grown using the chemical vapor transport (CVT) technique with iodine as the transport agent (5 mg/cc). High-purity niobium (99.99%, Sigma-Aldrich), selenium (99.999%, Sigma-Aldrich), and tellurium (99.99%, Sigma-Aldrich) powders were weighed in the appropriate stoichiometric ratios and thoroughly ground to ensure homogeneity. The mixed powders were then sealed in an evacuated quartz ampoule under high vacuum. The sealed quartz tube was placed in a two-zone furnace with a temperature gradient of 100 °C between the source and growth zone. The source zone temperature was maintained at 850 °C, while the growth zone was kept at 750 °C. After a growth period of 15 days, the ampoule was removed from the furnace, and shiny plate-like single crystals were obtained at the colder end of the tube. The structural quality and phase purity of the crystals were examined using both single-crystal and powder X-ray diffraction (XRD). Electrical transport measurements were conducted on CFM equipped with an 8 T superconducting magnet over the temperature range of 1.6–300 K. Magnetisation measurements are done on MPMS-SQUID Magnetometer. And penetration depth measurement is performed using tunnel diode oscillator technique.

# III. RESULTS AND DISCUSSION

## a. Sample characterisation

The Rietveld refinement is done on powdered crystals which shows the sample exhibit 2H-polytype and belong to $P6_3/mmc$ space group similar to its parent 2H-$NbSe_2$ compound. Te substitution does not form any other distinct polytype [ figure 1]. The lattice parameters obtained are $a = b = 3.45Å$ and $c = 12.72Å$ with $\alpha = \beta = 90°$ and $\gamma = 120°$. For comparison pristine 2H-$NbSe_2$ possesses lattice parameters $a = b = 3.44Å$ and $c = 12.54Å$ with $\alpha = \beta = 90°$ and $\gamma = 120°$. The crystal structures of 2H-$NbSe_2$ and 2H-$NbSe_{1.8}Te_{0.2}$ were visualized using the VESTA software as displayed in the inset of figure 1(a). Inset (b) shows the single-crystal XRD patterns of both pristine and Te-doped sample, where the Bragg peaks correspond to the $(00l)$ reflections, indicating that the crystals grow preferentially along the c-axis. A clear shift of diffraction peaks upon Te substitution can be seen, which is consistent with the lattice expansion caused by the larger ionic radius of Te compared to Se [32,22]. This expansion is accompanied by local disorder created around chalcogen sites which is similar to quenched positional disorder since the substitution of Te is random at the Se site while retaining the global symmetry of the system. Although, the global symmetry of the system remains unaffected, the local environment at individual Nb centres ($D_{3h}$ symmetry) is distorted from random Se/Te substitution within trigonal prismatic Nb coordination. Inset (c) displays the Laue diffraction pattern, which confirms the high crystalline quality and single-crystalline nature of the grown samples.

HR-TEM imaging further supports the structural picture. Figure 2(a,b) shows well-defined lattice fringes that reflect the hexagonal symmetry of the sample. In the magnified image in figure 2(a), the atomic columns, marked by orange dots, form a regular hexagonal network. Locally, however, the lattice is not perfect. The red circles in figure 2(b) mark the sites whose contrast differs from that of the neighbouring sites, which may indicate local lattice distortions or defect sites. Such local distortions are consistent with the random substitution of the larger Te atoms at Se sites, which retains the global hexagonal symmetry while disturbing the local environment [33,34]. The elemental composition of the samples was further examined using energy-dispersive X-ray spectroscopy (EDX). The pristine 2H-$NbSe_2$ shows a composition close to the nominal stoichiometry, while the Te-doped sample ($x = 0.2$) shows a slight deviation from the intended Te concentration. No extra peaks are observed in the EDX spectrum [inset (i) of figure 2(b)], which indicates the absence of any impurity phase. Likewise, no secondary Te-rich phase is detected, which suggests that Te is incorporated at the Se sites. This agrees with the XRD results, where only the main reflections of the 2H phase appear, since a mixture of phases would give multiple coexisting peaks. Inset (ii) of figure 2(b) shows the SEM image of the as-grown crystal, which clearly reveals its layered morphology.

### b. Transport Measurement

The temperature dependence of the single crystal electrical resistivity was measured from 1.6 to 300 K using a standard four-probe technique. Below the superconducting transition temperature $T_c$, the Te-doped compound $(x = 0.2)$ exhibits a sharp drop in resistivity under zero applied magnetic field. The inset shows the superconducting transition with $T_{c,onset} = 4.77$ K and $T_{c,zero} = 4.4$ K [Figure 3(a)]. Above $T_c$, the sample shows typical metallic behaviour, with the resistivity decreasing monotonically upon cooling. Crucially, the characteristic charge density wave (CDW) transition is completely absent in our system, with no experimental signatures observed up to 300 K [Figure 3(a)]. Though complete CDW suppression at such modest level of Te-substitution was unexpected, and points to disorder introduced in the system due to Te substitution disrupting the local symmetry of the system which is strong enough to destabilise the CDW.

To evaluate the normal-state transport and the scattering mechanism, the resistivity data from 300 K down to 5 K were fitted using the Bloch-Grüneisen (BG) model, which accounts for electron-phonon scattering [35],

$$\rho(T) = \rho_0 + \rho_{BG}(T) \tag{1}$$

$$\text{where } \rho_{BG}(T) = A\left(\frac{T}{\theta_D}\right)^5 \int_0^{\frac{\theta_D}{T}} \frac{x^5}{(e^x - 1)(1 - e^{-x})}dx$$

Here, $\rho_0$ is the temperature-independent residual resistivity, $\theta_D$ is the Debye temperature, and $\rho_{BG}(T)$ describes the electron-phonon contribution. The fitting yielded parameters $\rho_0 = 0.415\ \text{m}\Omega-\text{cm}$ and $\theta_D = 178$ K. The value of $\rho_0$ is enhanced in comparison to the undoped compound which indicates the enhancement in elastic (impurity) scattering due to structural disorder of the system. Correspondingly, the lower RRR (Residual Resistivity Ratio) = 2.6 value of Te doped sample places the system in the dirty limit, which reflects the decrease in contribution of phonon scattering as compared to the dominant impurity scattering now. As we know 2H-$NbSe_2$ has a multiband Fermi surface having Nb 4d sheets around Γ and K points, the impurity scattering does not act the same across all bands. This band selective scattering disrupts the nesting condition consistent with the observed CDW suppression and unequal scattering rates across bands.

### c. Magnetisation Measurement

Temperature-dependent magnetization measurements were systematically performed under both zero-field-cooled warming (ZFCW) and field-cooled warming (FCW) protocols. A pronounced thermomagnetic irreversibility, characterized by a clear bifurcation between the ZFCW and FCW curves emerges at approximately 4.4 K [Figure 3(b)]. This onset temperature aligns precisely with the superconducting transition temperature $T_{c,onset}$ extracted from our electrical resistivity data. At low temperatures, the sample exhibits a superconducting shielding fraction exceeding 80%, thereby unambiguously confirming the bulk nature of the superconducting state. To evaluate the low-field vortex dynamics and baseline magnetic characteristics, the full isothermal magnetization (M-H) loop was recorded at a base temperature of 2K [inset, Figure 3(c)]. The central region of the M-H curve displays a highly symmetric hysteretic opening with a sharp diamagnetic peak near zero field, typical of a type-II superconducting phase. To evaluate the lower critical field $H_{c1}$, field-dependent isothermal magnetization (M-H) curves were investigated. The experimental $H_{c1}$ values at discrete temperatures were precisely determined by identifying the point of initial deviation from the linear, perfectly diamagnetic Meissner baseline as shown in the inset of Figure 3(c) [36]. The temperature dependence of the lower critical field $H_{c1}(T)$, was subsequently analyzed using the conventional phenomenological Ginzburg-Landau (GL) model [37], expressed by equation (2) as

$$H_{c1}(T) = H_{c1}(0)(1 - t^2) \tag{2}$$

where $t = \frac{T}{T_c}$, The fitting in shown in Figure 3(c), which gives $H_{c1}$=24.5 Oe, for $H \parallel c$.

### d. Anisotropic Properties

In type-II superconductors, the destruction of superconductivity under an applied magnetic field occurs mainly through two mechanisms: orbital pair breaking and Pauli paramagnetic limiting. In the orbital limiting mechanism, the applied magnetic field exerts a Lorentz force on moving electrons, which bends their trajectories and leads to the formation of circulating supercurrents or vortices within the material. When the kinetic energy associated with these circulating currents exceeds the superconducting condensation energy, the Cooper pairs are broken and superconductivity is suppressed. In contrast, the Pauli paramagnetic effect arises from Zeeman splitting of electron spins in an external magnetic field.

When the magnetic field becomes sufficiently strong, it aligns the electron spins along the field direction, thereby breaking the singlet Cooper pairs. The Pauli limiting field for a conventional superconductor is given by $H_P = 1.86\ T_c$ [38,39].

The temperature-dependent resistivity measurements were conducted under various applied magnetic fields for both field orientations ($H \parallel c$ and $H \perp c$) to determine the upper critical field, $H_{c2}(T)$. As the magnetic field increases, the superconducting transition systematically shifts toward lower temperatures. The experimental $H_{c2}$ values were extracted from the resistivity curves utilizing the intersection criterion giving the full $H_{c2}$ trace for both of the direction. Figure 4 illustrates the temperature dependence of the upper critical field.

At first the data was estimated using standard single band Werthamer-Helfand-Hohenberg (WHH) Model

$$\mu_0 H_{c2}^{orb} = -0.693 T_c \left(\frac{dH_{c2}}{dT}\right)_{T=T_c} \tag{3}$$

where $\frac{dH_{c2}}{dT}$ describes the slope near $T_c$. This model explains the data reasonably near $T_c$ but fails highly towards lower temperature. Such deviation is expected for multiband or band selective impurity scattering rather than single isotropic gap. Nevertheless, WHH slope gives a reasonable estimate of orbital limiting field i.e. $\mu_0 H_{c2,\perp c}^{orb} = 7.50$ T and $\mu_0 H_{c2,\parallel c}^{orb} = 3.2$ T. The Pauli paramagnetic limiting field in the weak coupling BCS framework is given by $H_p = 1.86\ T_c$ which for $T_c = 4.77$ K gives $H_p = 8.87$ T. Maki parameter is calculated to compare the strength of orbital and paramagnetic pair-breaking field, $\alpha_M = \sqrt{2}\frac{H_{c2}^{orb}}{H_p}$. From which $\alpha_M^{\perp c} = 1.20$ and $\alpha_M^{\parallel c} = 0.52$. $\alpha_M^{\perp c} > 1$ demonstrates the significant paramagnetic pair breaking, whereas for $H \parallel c$ the orbital effects are likely responsible for pair-breaking.

To further describes the deviation from single band experimental data were fitted using the conventional Ginzburg–Landau (GL) model, expressed as

$$H_{c2}(T) = H_{c2}(0)\left[\frac{1-t^2}{1+t^2}\right], \text{where } t = T/T_c \tag{4}$$

where $H_{c2}(0)$ denotes the upper critical field at zero temperature and $\frac{T}{T_c}$ represents the reduced temperature. However, the experimental data exhibit a pronounced upward curvature at low temperatures, deviating significantly from the standard GL prediction. This type of anomalous behavior is a well-known signature of multiband superconductivity, frequently observed in distinct multi-gap systems such as $MgB_2$ ,various iron-based superconductors and several other superconductors [40,41,42,43]. Consequently, to accurately capture and describe the intrinsic behaviour of the upper critical field over the entire temperature range, a two-band model was employed [44]. The two-band model is expressed as

$$\ln\frac{T_c}{T} = \frac{1}{2}\left[U(s) + U(\eta s) + \frac{\lambda_0}{\omega}\right] - \left\{\frac{1}{4}\left[U(s) - U(\eta s) - \frac{\lambda_-}{\omega}\right]^2 + \frac{\lambda_{12}\lambda_{21}}{\omega}\right\}^{1/2}, \tag{5}$$

$$H_{c2} = \frac{2\phi_0 T_s}{D_1};\ \eta = \frac{D_2}{D_1}, \text{ And } U(s) = \psi\left(s + \frac{1}{2}\right) - \psi\left(\frac{1}{2}\right)$$

Where $\lambda_- = \lambda_{11} - \lambda_{22}$, $\lambda_0 = (\lambda_-^2 + 4\lambda_{12}\lambda_{21})^{1/2}$ and $\omega = \lambda_{11}\lambda_{22} - \lambda_{12}\lambda_{21}$

Here, $\lambda_{11}$ and $\lambda_{22}$ represent the intraband coupling constants, while $\lambda_{12}$ and $\lambda_{21}$ correspond to the interband coupling constants. $D_1$ and $D_2$ are the electronic diffusivities associated with the two bands, $\phi_0$ is the magnetic flux quantum, and $\psi(x)$ denotes the digamma function.

The parameters for $H \perp c$ that we got from the two band are $D_1 = 2.2708 \text{cm}^2/\text{sec}$, $D_2 = 0.03 \text{cm}^2/\text{sec}$, $\lambda_{11} = 0.199$, $\lambda_{22} = 0.101$ and $\lambda_{12} = 0.085$, $\lambda_{21} = 0.133$. The $H_{c2}(0) = 11.49$ T is calculated from the extrapolation of two band model [45]. For $H \parallel c$, parameters from two band model fitting are $D_1 = 2.825 \text{ cm}^2/\text{sec}$, $D_2 = 0.0777 \text{cm}^2/\text{sec}$, $\lambda_{11} = 0.250$, $\lambda_{22} = 0.103$ and $\lambda_{12} = 0.081$, $\lambda_{21} = 0.127$. Highly asymmetric diffusivities D1 and D2 of the two bands say a lot about the disorder introduced by Te substitution. Disorder is not uniform across both the bands. In fact, band 1 is comparatively clean and band 2 is driven into the dirty limit. This asymmetry leads to band-selective scattering [46].

The anomalous upward curvature of the upper critical field is predominantly governed by the intra-band scattering asymmetry. Te substitution introduces disorder directly into the chalcogen layer, and this disorder affects the two bands unequally. Taken together, all this points to a band selective picture of Te substituted $NbSe_2$. The asymmetry between the two bands is mediated by interband coupling, which accounts for the deviation from the single band behaviour and enhanced $H_{c2}$ observed in our measurements. By using the experimentally obtained values of $H_{c1}(0)$ and $H_{c2}(0)$, several superconducting parameters such as the Ginzburg–Landau (GL) coherence length and magnetic penetration depth can be estimated. The GL coherence lengths for the two field orientations are calculated using

$$H_{c2}^{\parallel c} = \frac{\phi_0}{2\pi\xi_{\perp c}^2(0)},\ H_{c2}^{\perp c} = \frac{\phi_0}{2\pi\xi_{\parallel c}(0)\xi_{\perp c}(0)} \tag{6}$$

The lower critical field is related to the penetration depth through

$$H_{c1}^{\parallel c}(0) = \frac{\phi_0}{4\pi\lambda_{\perp c}^2}\ln\left(\frac{\lambda_{\perp c}(0)}{\xi_{\perp c}(0)}\right) \tag{7}$$

where is the magnetic flux quantum. By using the above equations, we get $\xi_{\parallel c} = 3.32$ nm, $\xi_{\perp c} = 8.60$ nm. And the GL parameter $\kappa$ and GL penetration length were calculated using set of equation

$$\frac{H_{c2}(0)}{H_{c1}(0)} = \frac{2\kappa^2}{\ln(\kappa)} \text{ and } \kappa^{\perp c} = \sqrt{\frac{\lambda_{ab}\lambda_c}{\xi_c\xi_{ab}}} \tag{8}$$

We get $\lambda^{\perp c} = 525.2 \text{ nm}, \kappa^{\perp c} = 50.2 > \frac{1}{\sqrt{2}}$, the system is classified as a type-II superconductor. The calculated upper critical field anisotropy ratio, $\gamma \approx 2.6$ quantitatively demonstrates the pronounced anisotropic nature of our sample. The moderate value of $\gamma$ points to the Quasi 2-Dimensional nature of the system when selenium sites are replaced by Te substitute on, it enhances the spin-orbit scattering inside the system, which is quite direct as Te (z=52) is significantly heavier in comparison to Se (z=34) and has stronger intrinsic spin-orbit coupling. Within the WHH framework, the spin orientations of conduction electrons are randomized by the finite spin-orbit scattering rate. Te atom substitution enhances the later and reduces the Zeeman pair-breaking effectively, which is evident by the $H_{c2}$ exceeding $H_p$. This behaviour is analogous to the behaviour of other heavy element chalcogenide superconductors i.e. $Ta_2Pd_xS_5$ in which $\alpha = 4.4$, shows that the strong spin-orbit scattering from heavy Ta(5d) and Pd(4d) atoms, were responsible for 3-time violation of Pauli limit. And, also in $Nb_2PdS_5$, the substitution of heavier elements leads to monotonic increase of $\frac{H_{c2}}{T_c}$, which confirm the direct role of atomic SOC in spin-orbit coupling tuning [47,48]. As the global symmetry of the system is centrosymmetric, the local environment of Nb is likely to be distorted due to Te substitution which could induce a local spin-orbit field superimposed on the atomic SOC scattering [49,50,51,52].

### e. Penetration depth and superfluid density

The pairing symmetry of $NbSe_{1.8}Te_{0.2}$ was systematically investigated through magnetic penetration depth measurements employing the tunnel diode oscillator (TDO) technique, a highly sensitive, contactless method well-suited to resolving subtle changes in the superfluid response. The measured resonant frequency shift was converted to the change in penetration depth $\Delta\lambda$ using the geometric calibration factor G = 2.27 Å/Hz [53]. A well-defined superconducting transition is clearly resolved in the temperature-dependent data.

The penetration depth analysis was carried outs into the low-temperature regime $(T < T_c)$, where the functional form of $\Delta\lambda(T)$ provides the most direct window into the symmetry of the superconducting order parameter. This sensitivity arises because, in this regime, $\Delta\lambda(T)$ is governed almost entirely by low-energy quasiparticle excitations occupying the lowest-lying states above the condensate. Since the energy distribution and availability of these excitations are dictated directly by the momentum-space structure of the superconducting gap, $\Delta\lambda(T)$ becomes acutely discriminating with respect to the presence or absence of nodes on the Fermi surface.

At first, the experimental data were analysed using the standard expression for a fully gapped, conventional BCS superconductor [54], valid in the limit $T << Tc$:

$$\Delta\lambda(T) = \lambda(0)\sqrt{\frac{\pi\Delta_0}{2K_BT}}\exp(\frac{-\Delta_0}{K_BT}) \tag{9}$$

where $\Delta_0$ denotes the superconducting gap magnitude at zero temperature. When the gap is fixed at the weak-coupling BCS value $\Delta_0 = 1.76K_BT_c$, this expression fails to reproduce the experimental data [Figure 5(a)]. The single-band exponential model systematically underpredicts the quasiparticle response at intermediate temperatures, indicating that the superconducting state departs significantly from conventional single-band s-wave behavior, a finding consistent with the multiband behaviour identified in the $H_{c2}$ analysis.

To test the possibility of nodal superconductivity also, the data were next analysed using a power-law expression $\Delta\lambda(T) = T^n$. The functional form of $\Delta\lambda(T)$ at low temperatures is a direct fingerprint of the quasiparticle density of states near the gap minimum, a d-wave order parameter, possessing line nodes on the Fermi surface, generates a linear quasiparticle DOS and consequently produces $\Delta\lambda \propto T$, a p-wave state with point nodes yields a quadratic DOS and $\Delta\lambda \propto T^2$ [Figure 5(b)]. Crucially, both nodal forms decrease monotonically and continuously toward zero as $T \rightarrow 0$, with no mechanism to produce a finite plateau. The experimental data rules out both scenarios decisively. Towards the low temperatures, $\Delta\lambda(T)$ shows saturating behaviour, forming a clear, flat baseline. Neither a linear nor a quadratic power law can accommodate this behaviour. This exponential freeze-out of quasiparticle excitations, manifesting as a low-temperature plateau in $\Delta\lambda(T)$, is the definitive thermodynamic signature of a fully closed, nodeless gap structure. Both d-wave and p-wave symmetries are thereby unambiguously excluded. A free-exponent power-law fit over the intermediate temperature range yields $n = 2.60$. While a clean nodeless s-wave superconductor is expected to show exponential behavior, fits over a restricted temperature window routinely return large effective exponents of n = 3 - 4. The depression of the fitted exponent below this range is a well-established consequence of impurity scattering, which populates sub-gap states and pulls the effective exponent toward lower values. An analogous trend is extensively documented in iron-based superconductors with sign-reversing s± order parameters, where non-magnetic interband disorder drives the exponent down substantially. It must be emphasised, however, that this analogy pertains strictly to the disorder-driven depression of the effective exponent, not to gap topology, $NbSe_{1.8}Te_{0.2}$ retains a nodeless s-wave order on both Fermi surface sheets, in contrast to the sign-reversing symmetry of iron-pnictides. The value $n = 2.60$ is therefore fully consistent with disordered or multiband nodeless superconductivity, and does not imply nodal behaviour [55].

To further elucidate this, the superfluid density is calculated using the formula $\rho_s = \left[\frac{\lambda(0)}{\lambda(T)}\right]^2$, where $\lambda(0)$ is fixed from $H_{c2}$ measurement. The data were then modelled within a two-band dirty-limit framework [56], in which the total superfluid density receives additive contributions from two distinct Fermi surface sheets:

$$\rho_s = x\rho_{s1} + (1 - x)\rho_{s2} \tag{10}$$

Where the x and (1-x) corresponds to normal state Drude weight of both the bands. Where, the contribution of each band is taken in dirty limit

$$\rho_s(T) = \frac{\Delta_i(T)}{\Delta_i(0)} \tanh(\frac{\Delta_i(T)}{2K_BT}) \tag{11}$$

where i = 1, 2 denotes the Nb-derived and Se-derived bands, respectively, with $\frac{\Delta_1}{K_BT_c} = 3.01$ and $\frac{\Delta_2}{K_BT_c} = 1.45$ , and band weights x = 0.72 and $(1 - x) = 0.28$ [Fig. 5(c)]. The two-band model thus yields two distinct gaps, with the larger gap on the Nb-derived band, which carries the dominant weight, indicating a multiband superconducting state in $NbSe_{1.8}Te_{0.2}$. The larger gap exceeds the weak-coupling BCS value ($\frac{\Delta_1}{K_BT_c} = 1.76$), indicating strong electron-phonon coupling on the Nb-derived Fermi sheet. The smaller gap lies below this value, which we attribute to weaker intrinsic pairing on the Se-derived sheet, further smeared by Te-induced disorder and interband scattering. This is consistent with a band-selective perturbation picture, in which Te substitution affects the Se-derived band more strongly than the Nb-derived band. Comparable multiband gap structures, sensitive to substitution and disorder, have been reported in iron-based superconductors and related intercalated or substituted dichalcogenides [57,58].

Chalcogen substitution acts simultaneously as chemical pressure and structural disorder. Together, these effects can broaden the Fermi surface features and weaken the nesting conditions and electron-phonon coupling that stabilise long-range CDW order, which likely explains its absence here. Disentangling the individual contributions of chemical pressure and structural disorder remains non-trivial.

.

## IV. Conclusion

In summary, we have presented a comprehensive investigation of the superconducting pairing symmetry in Te-substituted $NbSe_{2-x}Te_x$ (x = 0.2) single crystals grown by the chemical vapor transport method. Structural characterization confirms successful Te incorporation at the Se site, accompanied by a systematic expansion of the c-axis lattice parameter. Electrical transport measurements reveal a sharp superconducting transition at $T_{c,onset} = 4.77$ K with no CDW type anomaly up to 300K. This is attributed to the local distortions by Te substitution. $H_{c2}(T)$ along both field orientations, exhibits a pronounced anomalous upward curvature at low temperatures, which is a signature of multiband superconductivity. System sits in dirty limit as two bands are asymmetric nature and interband scattering enhanced by substitution. The extrapolated upper critical field exceeds the Pauli paramagnetic limit of 8.87 T, a violation corroborated by the Maki parameter. The low-temperature behaviour of the penetration depth unambiguously rules out single-band s-wave, p-wave, and d-wave pairing symmetries. The dirty-limit two-band framework reproduces the experimental data with excellent fidelity. The two superconducting gap ratios extracted from this analysis $\frac{\Delta_1}{K_B T_c} = 3.01$ and $\frac{\Delta_2}{K_B T_c} = 1.45$ firmly establish nodeless two-band s-wave superconductivity in $NbSe_{1.8}Te_{0.2}$. Taken together, these findings establish isovalent Te substitution as a remarkably clean and effective tuning handle for simultaneously controlling CDW order, superconductivity, and spin-orbit coupling in $NbSe_2$. This work deepens our understanding of competing quantum orders in layered transition metal dichalcogenides and opens new avenues toward engineering exotic quantum phases including topological superconductivity through controlled chemical disorder in these versatile platforms.

## Acknowledgement

M Yadav acknowledges UGC for providing SRF fellowship during this period of time. P Kumar thanks CSIR for SRF fellowship. We are also grateful to DST Nano-Mission project (Grant No. 10/2019(G)/6). We also thank CRF IIT-Delhi for magnetisation measurements.

# Figure Captions

Fig1. Rietveld refinement of powdered (crushed single crystals) $NbSe_{1.8}Te_{0.2}$. Inset (a) crystal structure of $NbSe_{1.8}Te_{0.2}$. (b) Single Crystal XRD of $NbSe_{2-x}Te_x$ $(x = 0, 0.2)$. (c) Shows Laue diffraction pattern of $NbSe_{1.8}Te_{0.2}$.

Fig2. HRTEM images of $NbSe_{1.8}Te_{0.2.}$ (a) Magnified insets of a lattice -resolved image. The left inset shows atomic column positions (orange dots) with possible vacant sites or defect centres marked by red circles. The right inset shows the same region with the hexagonal arrangement of atomic columns overlaid. (b) HRTEM image of another region, with the magnified inset showing local disorder and lattice irregularities (red circles).

Inset of (b) (i,ii) EDAX spectrum and SEM image of $NbSe_{1.8}Te_{0.2}$.

Fig3. (a) BG fit of resistivity vs temperature from 1.6 K to 300 K using four-probe method and inset of this figure shows the superconducting transition at 4.77 K. (b) Temperature dependence of magnetic susceptibility under ZFCW-FCW protocols with applied field H=10 Oe, showing superconducting transition at 4.4 K. (c) GL-fit of temperature dependence of lower critical field where values of Hc1 are extracted from low field M-H curve as shown in the inset. Upper inset of figure c shows complete M-H loop at 2K, showing type-II superconductor characteristics.

Fig4. $H_{c2}$ fitting using WHH single band and two band model for both direction $H \perp c$ and $H \parallel c$ showing deviation from single band behaviour. And lower inset of both figures shows temperature dependent resistivity under different applied magnetic field (a) $H \perp c$ and (b) $H \parallel c$, showing the suppression of superconducting transition towards lower temperatures with increasing field in both directions.

Fig5. Fitting of low temperature penetration depth behaviour using different model (a) experimental data is fitted using conventional single-gap BCS fit and a BCS model with higher gap value.

(b) Comparison of linear, quadratic and generalised power law fit.

(c) Shows the superfluid density fit where single s-wave does not reproduce experimental data satisfactorily while two-band give accurate description of experimental data, which indicates the presence of multiband superconductivity.

# Figure 1

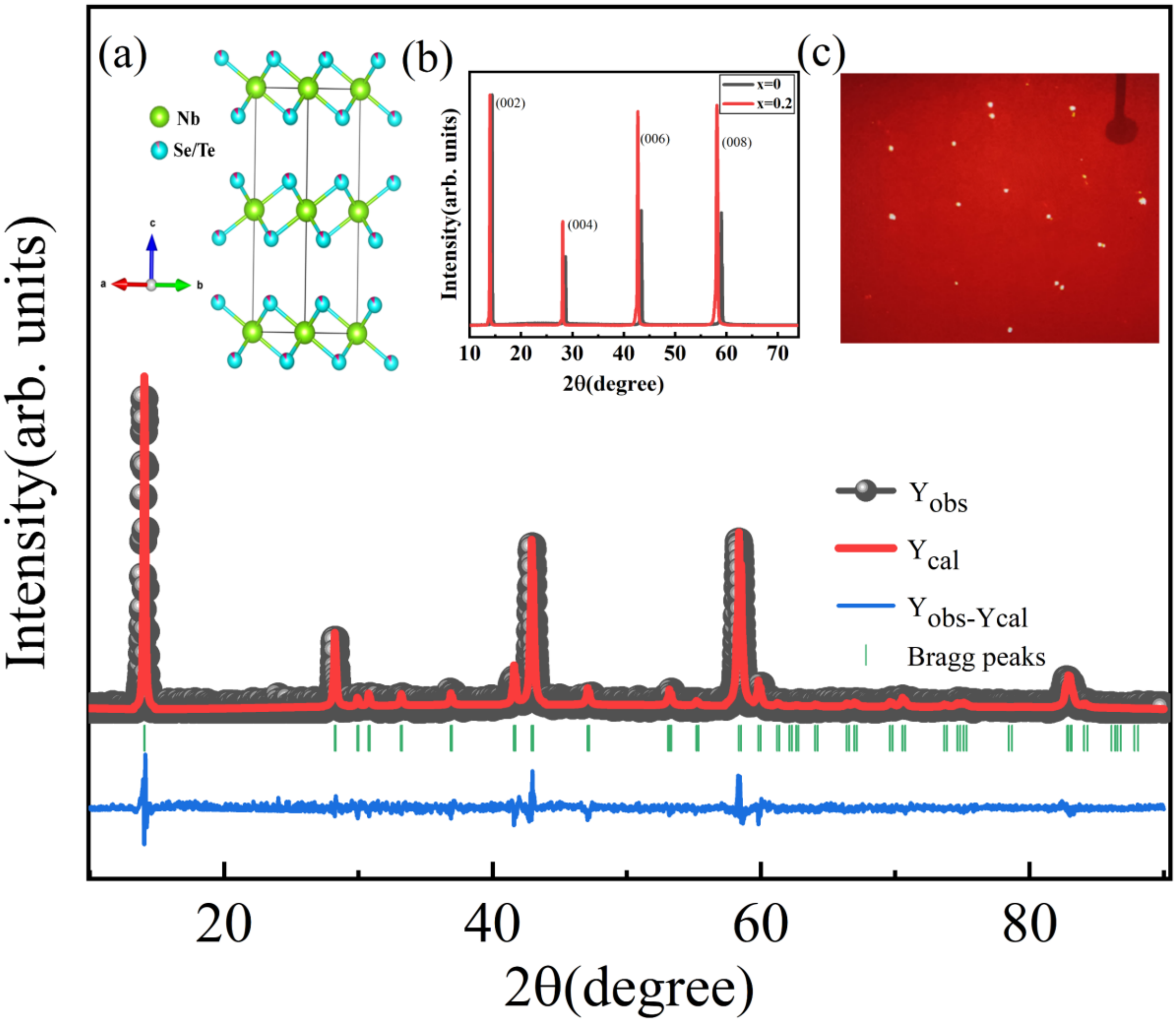

(a)
Nb
Se/Te
c
a
b
(b)
Intensity(arb. units)
x=0
x=0.2
(002)
(004)
(006)
(008)
10 20 30 40 50 60 70
2θ(degree)
(c)
Intensity(arb. units)
$Y_{obs}$
$Y_{cal}$
$Y_{obs-Ycal}$
Bragg peaks
20 40 60 80
2θ(degree)

# Figure2.

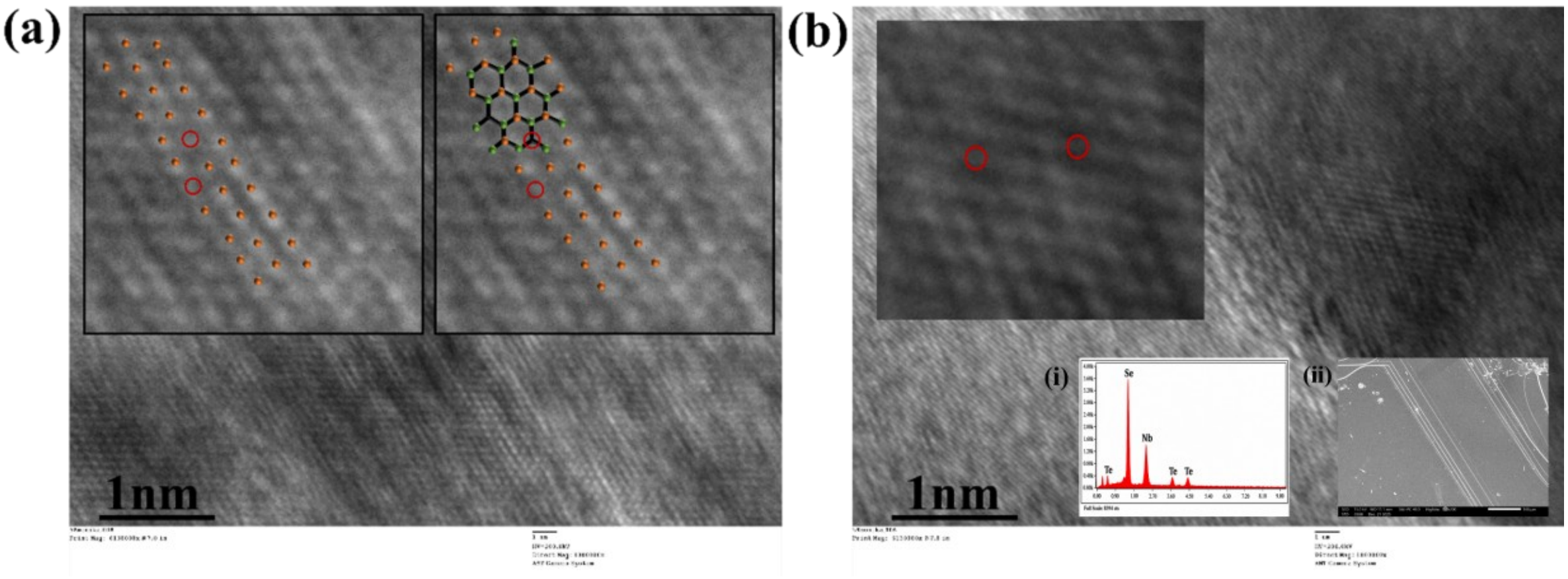

# Figure3.

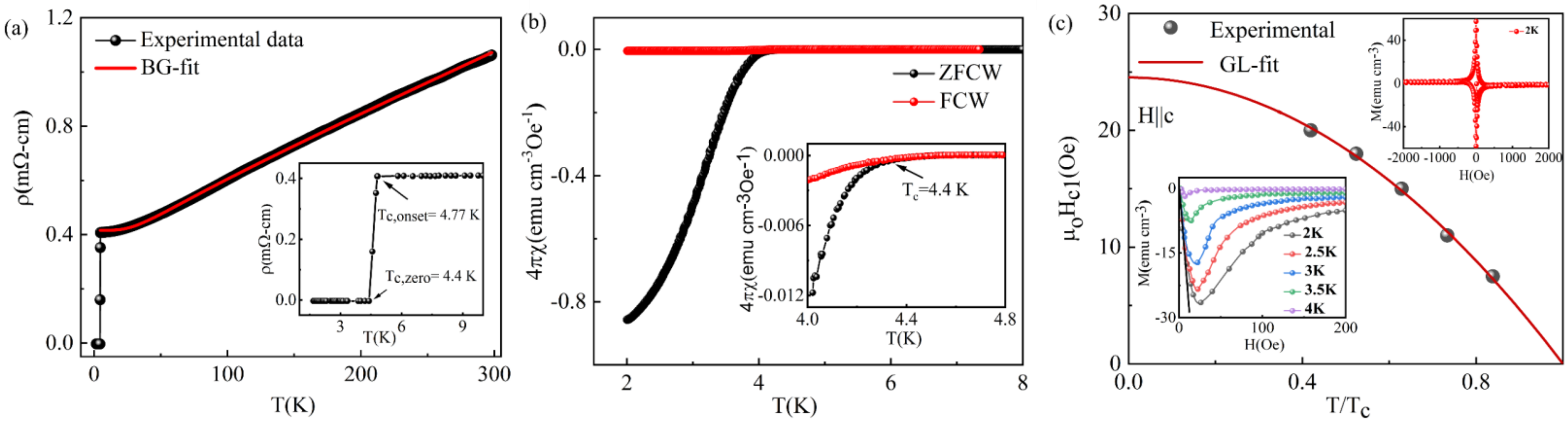

(a)
Experimental data
BG-fit
ρ(mΩ-cm)
0.0 0.4 0.8 1.2
T(K)
0 100 200 300
$T_{c,onset}$= 4.77 K
$T_{c,zero}$= 4.4 K
ρ(mΩ-cm)
0.0 0.2 0.4
T(K)
3 6 9
(b)
ZFCW
FCW
4πχ(emu $cm^{-3}Oe^{-1}$)
0.0 -0.4 -0.8
T(K)
2 4 6 8
$T_c$=4.4 K
4πχ(emu $cm^{-3}Oe^{-1}$)
0.000 -0.006 -0.012
T(K)
4.0 4.4 4.8
(c)
Experimental
GL-fit
H||c
$μ_oH_{c1}$(Oe)
0 10 20 30
$T/T_c$
0.0 0.4 0.8
2K
M(emu $cm^{-3}$)
40 0 -40
H(Oe)
-2000 -1000 0 1000 2000
2K
2.5K
3K
3.5K
4K
M(emu $cm^{-3}$)
0 -15 -30
H(Oe)
0 100 200

# Figure4.

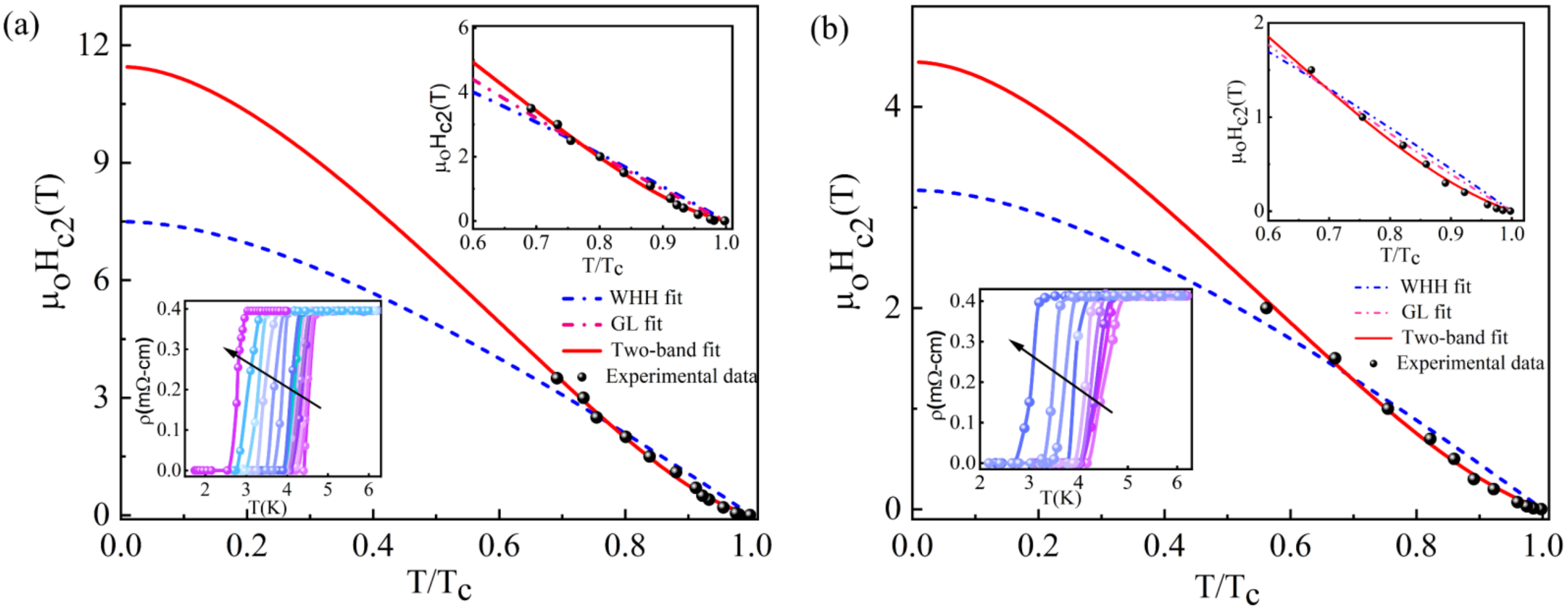

(a)
$\mu_oH_{c2}(T)$
12
9
6
3
0
0.0 0.2 0.4 0.6 0.8 1.0
$T/T_c$
WHH fit
GL fit
Two-band fit
Experimental data
$\mu_oH_{c2}(T)$
6
4
2
0
0.6 0.7 0.8 0.9 1.0
$T/T_c$
ρ(mΩ-cm)
0.4
0.3
0.2
0.1
0.0
2 3 4 5 6
T(K)
(b)
$\mu_oH_{c2}(T)$
4
2
0
0.0 0.2 0.4 0.6 0.8 1.0
$T/T_c$
WHH fit
GL fit
Two-band fit
Experimental data
$\mu_oH_{c2}(T)$
2
1
0
0.6 0.7 0.8 0.9 1.0
$T/T_c$
ρ(mΩ-cm)
0.4
0.3
0.2
0.1
0.0
2 3 4 5 6
T(K)

# Figure5.

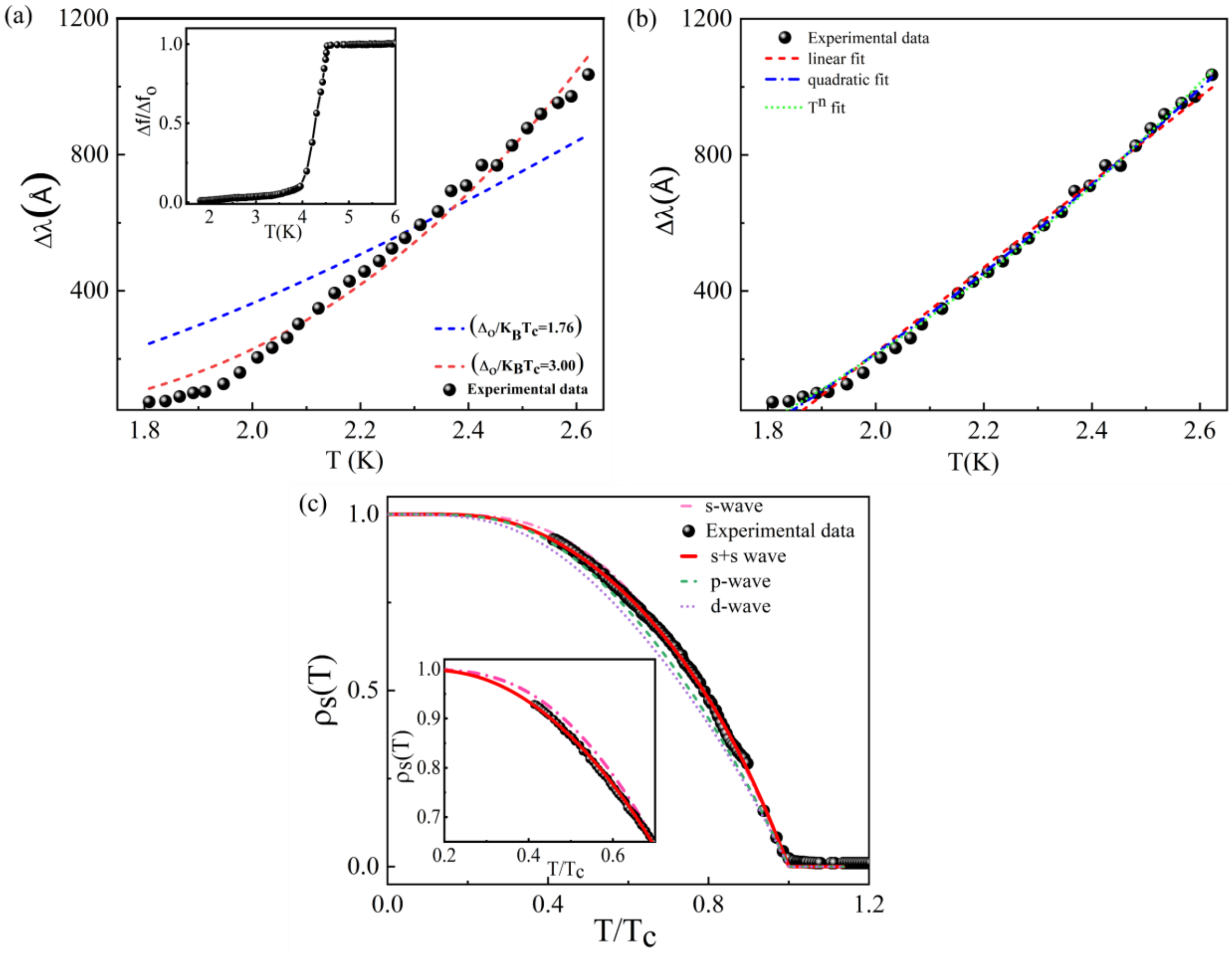

(a)
1200
800
400
$\Delta\lambda$(Å)
1.8 2.0 2.2 2.4 2.6
T (K)
$(\Delta_o/K_BT_c=1.76)$
$(\Delta_o/K_BT_c=3.00)$
Experimental data
1.0
0.5
0.0
$\Delta f/\Delta f_o$
2 3 4 5 6
T(K)
(b)
1200
800
400
$\Delta\lambda$(Å)
1.8 2.0 2.2 2.4 2.6
T(K)
Experimental data
linear fit
quadratic fit
$T^n$ fit
(c)
1.0
0.5
0.0
$\rho_S(T)$
0.0 0.4 0.8 1.2
$T/T_C$
s-wave
Experimental data
s+s wave
p-wave
d-wave
1.0
0.9
0.8
0.7
$\rho_S(T)$
0.2 0.4 0.6
$T/T_C$